# Phonon mean free path spectra of thermal conductivity of GaN and AlN measured by broad-band frequency-domain thermoreflectance

Yan Li[1,#], Liang Zhong[1,#], Haoran Chen[1], Jingyi Hu[1,2,3], Xiaoxiang Yu[1,2,3,a)] and Jiayu Dai[1,2,3,b)]

[1] *College of Science, National University of Defense Technology, Changsha 410073, China*
[2] *National Key Laboratory of Terahertz Perception and Communication, National University of Defense Technology, Changsha 410073, China*
[3] *Hunan Research Center of the Basic Discipline for Physical States and Hunan Key Laboratory of Extreme Matter and Applications, National University of Defense Technology, Changsha 410073, China*

# Y.L. and L.Z. contributed equally to this work.
a) Corresponding author, E-mail address: xxyu@nudt.edu.cn
b) Corresponding author, E-mail address: jydai@nudt.edu.cn

## ABSTRACT

Thermal conductivities of group-III nitrides are essential for heat dissipation of high-power electronics. However, previous studies have generally required measurements on multiple samples of different thicknesses and cannot fully exclude the effects of thickness-dependent sample quality and measurement sensitivity. Here, we investigate the phonon mean free path (MFP) spectra of thermal conductivity for different GaN and AlN single crystals at 300 K using broadband frequency-domain thermoreflectance (BB-FDTR) with a broad modulation frequency range up to 200 MHz, which enables sub-micrometer thermal penetration depths. We observe a dopant-dependent effect on thermal conductivity of GaN, namely negligible influence of Si doping whereas Fe-doping-induced broad suppression on phonon transport with MFP larger than about 1 µm. AlN exhibits a higher thermal conductivity than undoped GaN, however, their effective thermal conductivities are both close to 110 W $m^{-1}$ $K^{-1}$ at a thermal penetration depth of about 0.5 µm. These results establish an important experimental benchmark and clarify the size dependence of thermal transport in group-III nitrides, with direct implications for thermal management in high-power electronics with sub-micrometer-thickness multilayer heterostructure.

## I. INTRODUCTION

Gallium nitride (GaN) and aluminum nitride (AlN) are promising wide-bandgap semiconductors for high-power radio-frequency electronics, power electronics, and ultraviolet optoelectronics.[1–5] Their thermal transport properties are particularly important because heat generated in confined active regions must be transferred efficiently to the surrounding material.[6–10] Single-crystal AlN is an attractive substrate for GaN-based devices owing to its high thermal conductivity and structural compatibility with GaN.[9,11–13] However, as the characteristic dimension of heat sources approaches the mean free paths (MFPs) of heat-carrying phonons, the thermal response may deviate from that predicted using a length-independent bulk thermal conductivity.[14–17]

Phonons with different frequencies, group velocities, and relaxation times contribute differently to heat conduction.[7,18] When the characteristic length of a thermal disturbance becomes comparable to their MFPs, the apparent conductivity inferred from a Fourier diffusion model can decrease.[14,15,19] Broadband frequency-domain thermoreflectance (BB-FDTR) provides an experimental approach for probing such scale-dependent transport by varying the heating modulation frequency.[20–22]

Freedman et al. reported MFP-sensitive conductivity spectra for crystalline semiconductors, including GaN and AlN.[18] Recently, Li et al. extended BB-FDTR measurements to 200 MHz using heterodyne detection and investigated impurity-dependent phonon transport in $\beta$-$Ga_2O_3$.[23] For nitride crystals, differences in doping and crystal quality motivate comparative measurements under consistent experimental and inversion conditions.[24–27]

In this work, we compare the thermal responses of four single-crystal nitride samples, focusing on the effects associated with Si and Fe doping in GaN and the contrast between undoped GaN and AlN. To reduce compensation between the fitted conductivity and interfacial conductance, we first calibrate the latter within a high-sensitivity frequency interval and subsequently extract the frequency-dependent effective conductivity with a fixed interface parameter.

# II. EXPERIMENTAL METHODS

## A. Samples and BB-FDTR measurements

The four samples were supplied by the Institute of Advanced Semiconductor Materials (IASEMI; supplier name to be confirmed). The thicknesses of Si-doped, Fe-doped, and undoped GaN were 391, 341, and 380 µm, respectively, and the nominal thickness of undoped AlN was 500 ± 50 µm. The GaN samples were c-plane (0001) crystals; the specified orientation deviation of AlN from {0001} was no greater than 0.5°. An approximately 70 nm Al transducer layer was used on each crystal. The dopant concentrations were not available in the present dataset. All measurements were conducted at 300 K.

The BB-FDTR method follows the broadband thermoreflectance approach described in Ref. 23. A periodically modulated pump beam heats the Al transducer, and the corresponding modulation of the reflected probe intensity provides the thermal phase response.[21,22,28] The heating modulation frequency spans 100 kHz–200 MHz. Gaussian pump and probe beam radii of 3.8 and 1.8 µm, respectively, were used in the thermal model. For repeated measurements, the in-phase and quadrature signals were averaged before phase extraction. The volumetric heat capacities of Al, GaN, and AlN were fixed at 2.44, 2.64, and 2.68 MJ $m^{-3}$ $K^{-1}$, respectively, and the Al conductivity was fixed at 237 W $m^{-1}$ $K^{-1}$.

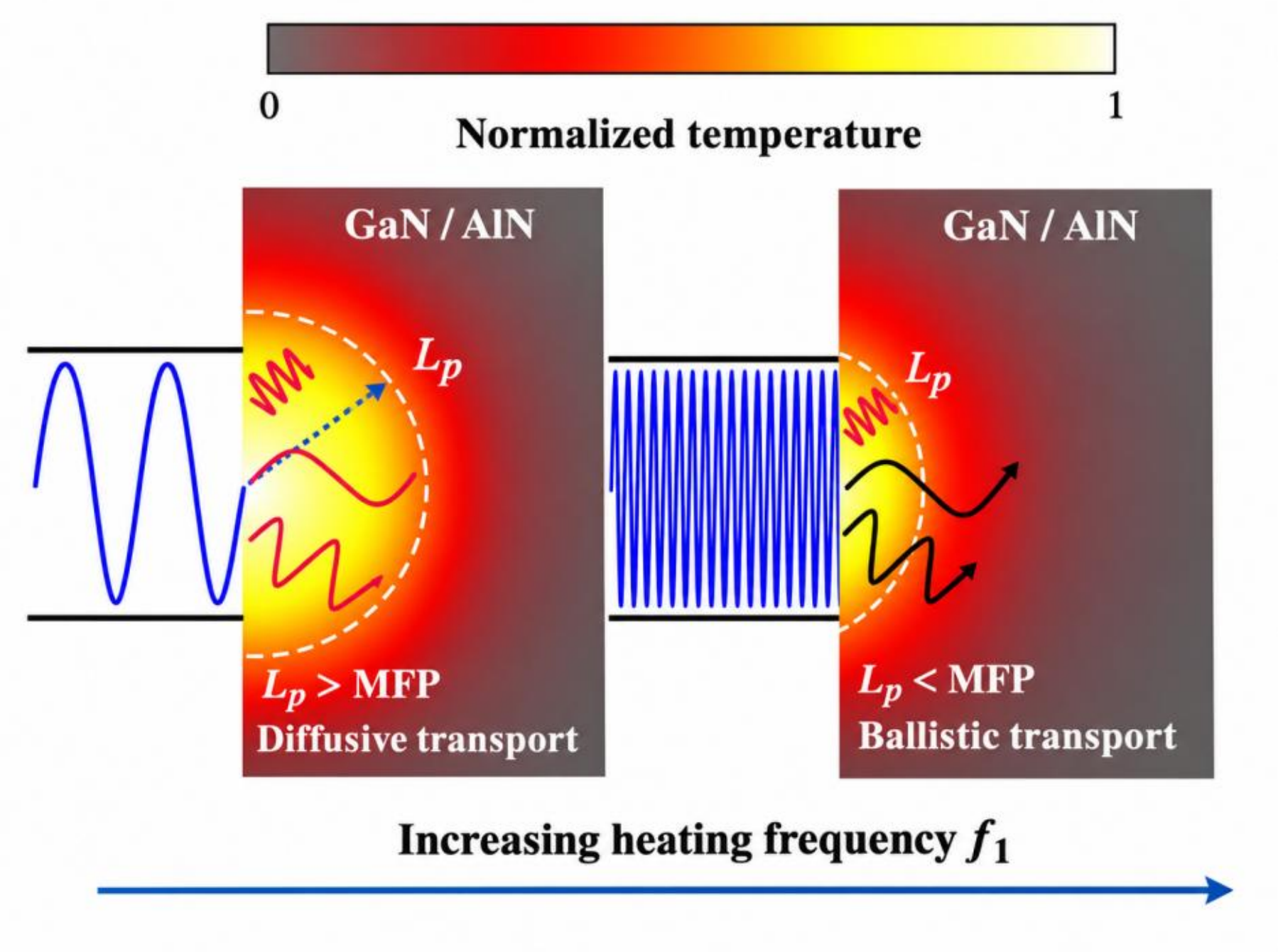

FIG. 1. Conceptual illustration of the thermal penetration depth in GaN and AlN at low and high heating frequencies. The dashed boundaries indicate characteristic thermal length scales; the schematic is not a quantitative temperature-field simulation.

The thermal phase was analyzed using an axisymmetric heat-diffusion model with a fixed conductivity ratio (kz/kr = 1.00 for GaN and 1.05 for AlN in the saved fitting configuration).[22,28] Details of the thermal model, sensitivity analysis, numerical constraints and uncertainty propagation are provided in Sections S1–S3 of the Supplementary Material.[23,29,30]

## III. RESULTS AND DISCUSSION

### A. Full-band thermophysical properties

Table I summarizes the full-band constant-conductivity fits and the conditional one-standard-deviation uncertainty estimates. The phase root-mean-square residuals range from 0.689° to 1.118°. The Si-doped and undoped GaN samples have nearly identical central conductivities, whereas the value for Fe-doped GaN is 11.6% lower than that for undoped GaN. The full-band AlN conductivity is 21.9% higher than that of undoped GaN. These values are reference estimates rather than independently established bulk limits.[11,12,18,26] The repeated-sweep fitting statistics for AlN are provided in Fig. S1 of the Supplementary Material.

TABLE I. Full-band thermal conductivity and interfacial thermal conductance, conditional 1σ uncertainties, phase RMS residuals, and repeat-sweep counts. † AlN uncertainties refer to the earlier isotropic statistical baseline (k = 236.07 W $m^{-1}$ $K^{-1}$, G = 58.85 MW $m^{-2}$ $K^{-1}$); see Fig. S1.

| Sample | k (W $m^{-1}$ $K^{-1}$) | G (MW $m^{-2}$ $K^{-1}$) | RMS (°) | Sweeps |
| --- | --- | --- | --- | --- |
| Si-doped GaN | 198.55 ± 12.98 | 70.04 ± 10.25 | 0.6894 | 114 |
| Fe-doped GaN | 175.56 ± 13.92 | 70.99 ± 10.01 | 0.9017 | 163 |
| Undoped GaN | 198.68 ± 18.26 | 67.10 ± 9.21 | 1.1179 | 106 |
| Undoped AlN | 242.12 ± 24.77† | 58.68 ± 8.13† | 0.7123 | 134 |

## B. Sensitivity-guided sliding-window inversion

Figure 2 illustrates the sensitivity-guided inversion using undoped AlN as a representative example, with all three panels displayed over 1–100 MHz. For each crystal, 15 consecutive frequency points centered on the maximum absolute interface sensitivity were used to jointly fit G and the local conductivity. The calibrated G values for Si-doped GaN, Fe-doped GaN, undoped GaN, and undoped AlN were 76.83, 78.88, 73.02, and 64.60 MW $m^{-2}$ $K^{-1}$, respectively. Subsequently, G was held fixed while an effective conductivity was fitted within each 17-point sliding window. For AlN, the full-band constant-conductivity fit has a phase RMS of 0.7123°, whereas the sliding-window phase reconstruction yields 0.4668°. This improved descriptive fit is consistent with a frequency-dependent effective conductivity, although it is not by itself proof of quasiballistic transport.[14,20,23] Neighboring windows share data and are therefore correlated.

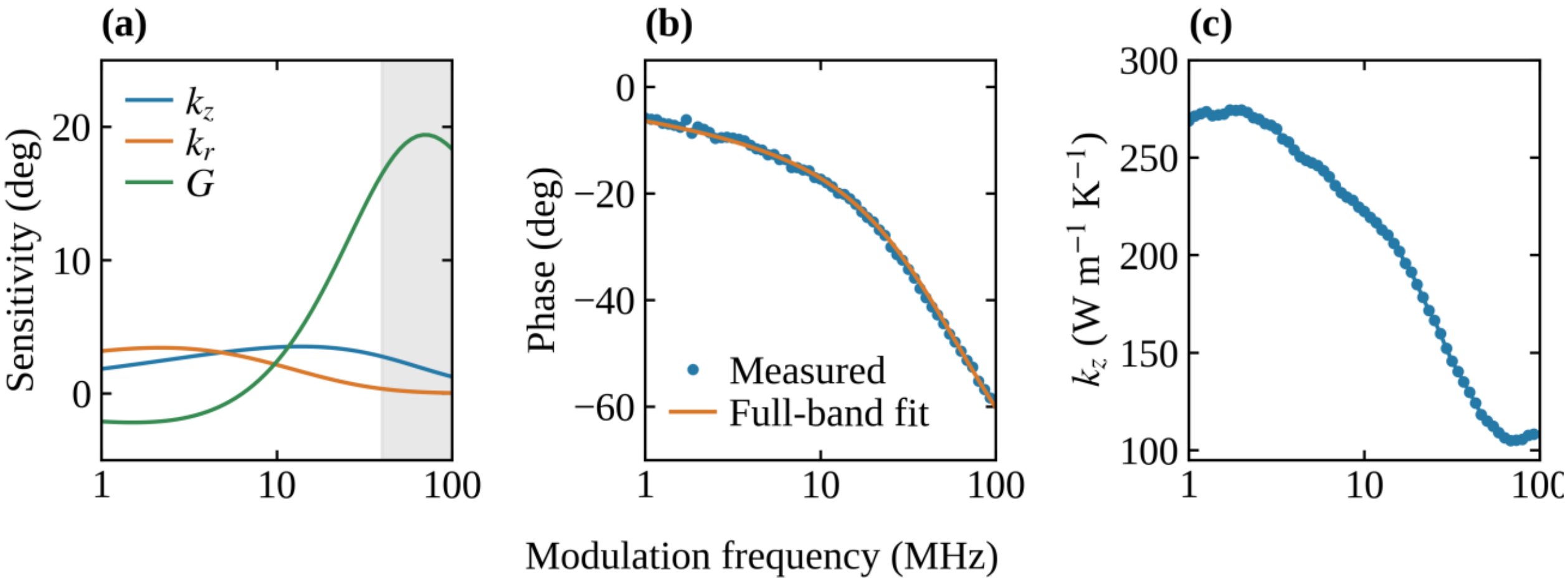

FIG. 2. Representative BB-FDTR analysis of undoped AlN over the displayed modulation-frequency range of 1–100 MHz: (a) phase sensitivities evaluated at the saved independent full-band fitting point; shading marks the displayed portion of the 15-point interface-conductance calibration interval selected from the fixed-ratio fit. (b) Measured phase and full-band fit (full-band RMS = 0.7123°). (c) Effective conductivity from the 17-point windows after excluding the first 20 low-frequency windows.

## C. Phonon mean free path spectra

The effective conductivity decreases as the heating frequency increases, consistent with a reduction in the contribution of phonons whose MFPs are comparable to or exceed the probed length scale.[14,15,18,20] The characteristic thermal penetration depth of a harmonically heated diffusive medium is

$$d(f) = \sqrt{\frac{k_{\mathrm{eff}}(f)}{\pi f C}} \quad (1)$$

where the conductivity obtained from each window is used together with its representative frequency and the sample volumetric heat capacity. Mapping the frequency-dependent conductivity onto the thermal penetration depth provides an MFP-sensitive conductivity spectrum.[18,20,21] For comparison, in the relaxation-time approximation the projected phonon MFP and theoretical cumulative conductivity are expressed as

$$\Lambda_{\lambda,z} = |v_{\lambda,z}|\tau_{\lambda}, \quad k_{\mathrm{acc}}(L) = \sum_{\Lambda_{\lambda,z} \leq L} C_{\lambda} v_{\lambda,z}^{2} \tau_{\lambda} \quad (2)$$

where λ labels a phonon mode, C is its volume-normalized modal heat capacity, v is its group velocity component along z, τ is its relaxation time, and L is the MFP cutoff. The experimental penetration depth and theoretical MFP cutoff have different physical meanings: finite-scale transport generally involves a continuous suppression of modal contributions rather than a sharp cutoff.[16,31,32] We therefore compare their trends on a common length axis without identifying the two spectra point by point.

## D. Spectral uncertainty estimation

The window-specific conditional uncertainty was obtained by linearized least-squares propagation over all 17 frequencies in each window (Supplementary Material, Sec. S3).[29,30] The local phase residuals were used to estimate the variance under an independent, equal-variance residual assumption; the calibrated interface conductance and other model inputs were held fixed. The shaded areas in Figs. 3(a) and 4(a) represent ±1 conditional standard uncertainty in conductivity at the nominal penetration depth. The overlapping windows introduce correlations between neighboring estimates. Only central predictions are shown in the thickness-domain panels.

## E. Reconstruction of thickness-dependent thermal conductivity

To compare the measured spectra with independent thickness-dependent film experiments, we reconstruct the cross-plane thermal conductivity of a film of thickness L using a continuous suppression function. Following Vermeersch et al. and its application to epitaxial $\alpha\text{-}Ga_2O_3$ films[32,33], the contribution of a mode with projected MFP Λ is weighted by

$$S_{\perp}(\Lambda, L) = \frac{1}{1+2\Lambda/L} \quad (3)$$

For a discrete cumulative conductivity spectrum, the film conductivity is approximated by

$$k_{film}(L) \approx \sum_{i=1}^{N-1} \frac{K_{i+1}-K_i}{1+(\Lambda_i+\Lambda_{i+1})/L} \quad (4)$$

Here the projected MFPs and cumulative conductivities are sorted in increasing length. The same quadrature is applied to the literature calculation spectra and to the present BB-FDTR spectra, using the one-dimensional penetration depth as an approximate MFP coordinate only for the latter. This is a model-based prediction, not a direct measurement of film conductivity. The supplied theoretical curves are digitized literature data; the direction and available length range are retained, including the scalar AlN calculation as a qualitative comparison.[26,34–38]

A nondecreasing isotonic fit was applied to the input spectra before differencing. The first 20 low-frequency windows were excluded from the present spectra, leaving 62 points per sample. To retain the nonzero cumulative contribution below the first available length, it was placed at half that length in the central reconstruction, adding the first cumulative conductivity divided by one plus the ratio of the first length to film thickness to Eq. (4). Contributions beyond the largest available length were not extrapolated; thus, truncated literature spectra yield partial-range predictions. The reconstruction depends on these endpoint assumptions.

## F. Doping-dependent GaN spectra and thickness predictions

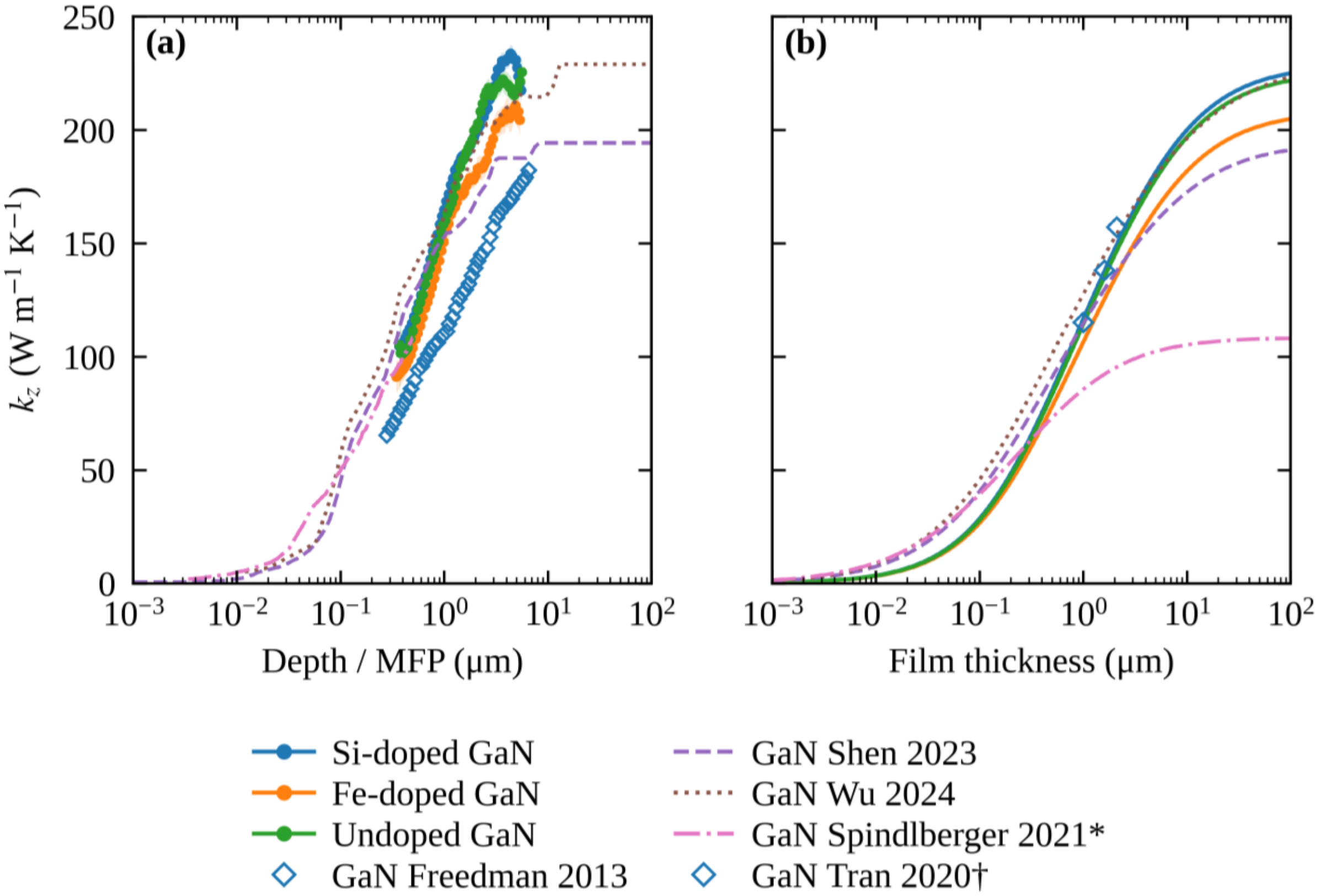

FIG. 3. (a) MFP-sensitive conductivity spectra for Si-doped, Fe-doped and undoped GaN; shaded regions denote conditional $\pm 1\sigma$ for the present measurements. Experimental length denotes thermal penetration depth and calculated length denotes MFP cutoff.[18,34–36] (b) Thickness-dependent conductivity reconstructed using Eq. (4), with literature film measurements shown as open symbols.[39] Solid lines are present-data predictions; dashed, dotted and dash-dotted lines are literature-spectrum reconstructions. * Partial spectral coverage. † Film data pending original-source verification.

Figure 3 compares the MFP-sensitive spectra and reconstructed thickness dependence of the three GaN samples. At a film thickness of 1 μm, the central conditional predictions are 116.6, 106.4, and 114.2 W m$^{-1}$ K$^{-1}$ for Si-doped, Fe-doped, and undoped GaN, respectively. These results retain the lower central conductivity of Fe-doped GaN. Comparison with independent film measurements is conditional on the suppression model and the treatment of unresolved MFP contributions.

The differences between the doped and undoped samples may reflect impurity and defect scattering.[19,23–27] However, the present experiment does not isolate an individual scattering mechanism, and the statistical significance of the spectral differences requires window-specific uncertainties. Variations in epitaxial film quality and interface properties can additionally affect the comparison with bulk-crystal-derived predictions.[11,13,39–41]

## G. Comparison of GaN and AlN spectra and thickness predictions

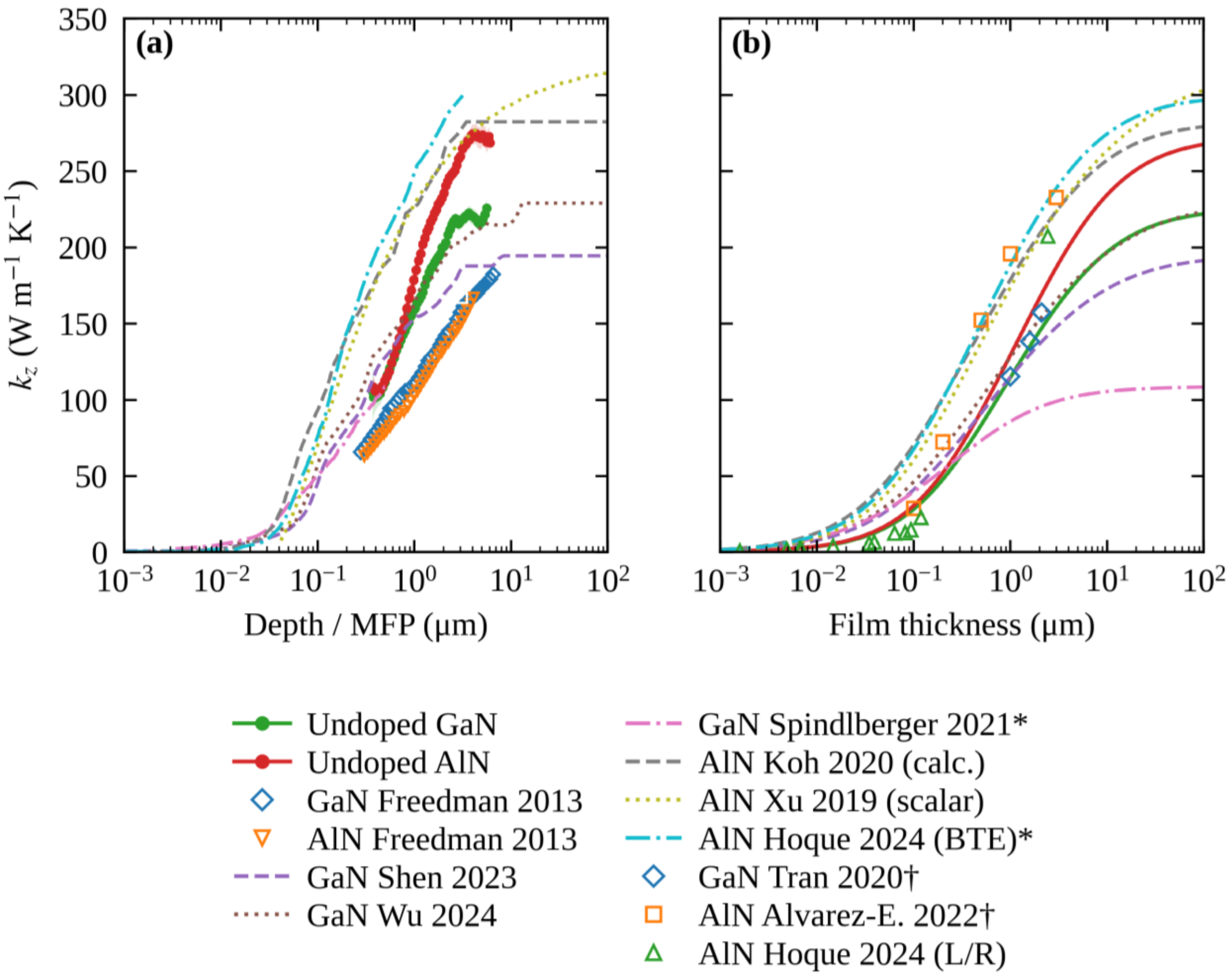

FIG. 4. (a) MFP-sensitive spectra of undoped GaN and AlN, with conditional $\pm 1\sigma$ shading for the present measurements only.[18,26,34–38] (b) Thickness-dependent reconstructions and independent film data. Solid lines: BB-FDTR-derived central predictions; non-solid lines: literature-spectrum reconstructions; open symbols: film measurements.[38,39,42] Hoque AlN points are effective conductivities obtained from L/R under the original interface-resistance assumption.[38] * Partial spectral coverage. † Film data pending original-source verification.

Figure 4 compares the spectra and thickness-domain predictions for undoped GaN and AlN. The measured AlN spectrum lies below several calculated cumulative spectra at shorter characteristic lengths, a discrepancy that can contribute to differences in the thickness-domain predictions. At 1 μm, the central conditional predictions are 114.2 and 128.9 W m$^{-1}$ K$^{-1}$ for GaN and AlN, respectively. The AlN conductivity advantage is retained at larger thicknesses, but its magnitude depends on unresolved spectral contributions and the suppression model. Ultrathin AlN effective conductivities inferred from thermal resistance cannot be treated as intrinsic film conductivities when interface contributions are unresolved.[37,38,42]

The thickness-domain comparison provides a route to assess whether spectra extracted from unmodified single crystals can predict finite-thickness transport. However, the present reconstruction depends on the sharp-cutoff interpretation of BB-FDTR penetration depth and on the assumed film suppression function.[16,31,32] Agreement with selected film data therefore does not constitute an independent validation of the intrinsic MFP distribution. Conversely, deviations may arise from the distinct boundary conditions, film microstructure, thermal resistance definition, and incomplete spectral coverage.[13,36,37,41,42]

# IV. CONCLUSION

In summary, broadband thermoreflectance measurements of four GaN and AlN single crystals at 300 K reveal scale-dependent effective thermal conductivity. Fe-doped GaN exhibits lower central conductivity estimates than the other GaN samples over most of the investigated range, and the conductivity contrast between undoped GaN and AlN diminishes toward shorter thermal penetration depths. The measured proxy spectra and literature cumulative spectra were further mapped into the film-thickness domain using a common suppression model. This comparison provides a conditional experimental route to predicting finite-thickness thermal transport without preparing multiple film thicknesses, subject to uncertainty in the spectral mapping and unresolved contributions.

See the Supplementary Material for the heat-diffusion model, sensitivity-guided fitting procedure, uncertainty propagation, and repeated-sweep fitting statistics of undoped AlN.

# ACKNOWLEDGMENTS

This work was supported by the Science and Technology Program of Changsha (Grant No. kq2601004), the National Natural Science Foundation of China (Grant Nos. 12534013 and 12304307), the Innovation Research Foundation of National University of Defense Technology, and the Science and Technology Innovation Program of Hunan Province (Grant Nos. 2025ZYJ001 and 2021RC4026).

# AUTHOR DECLARATIONS

## Conflict of Interest

The authors have no conflicts to disclose.

## Author Contributions

Yan Li and Liang Zhong contributed equally to this work.

**Yan Li:** Data curation (equal); Formal analysis (equal); Investigation (equal); Methodology (equal); Software (equal); Validation (equal); Visualization (equal); Writing – original draft (equal); Writing – review & editing (equal). **Liang Zhong:** Investigation (equal); Methodology (equal); Supervision (supporting); Validation (equal); Writing – review & editing (equal). **Haoran Chen:** Investigation (equal); Methodology (equal); Validation (equal); Writing – review & editing (equal). **Jingyi Hu:** Supervision (equal); Writing – review & editing (equal). **Xiaoxiang Yu:** Supervision (equal); Writing – review & editing (equal). **Jiayu Dai:** Supervision (lead); Writing – review & editing (equal).

# DATA AVAILABILITY

The data that support the findings of this study are available from the corresponding authors upon reasonable request.